# Separating Measurement Artifacts from Endurance Degradation in $HfO_x$-Based FeFETs

Gilad Zilberman[1†], Mor-Mordechai Dahan[1†], Yair Keller[1], Halid Mulaosmanovic[2], Stefan Dünkel[2], Johannes Müller[2], Sven Beyer[2], and Eilam Yalon[1*]

*[1]Viterbi Faculty of Electrical and Computer Engineering, Technion–Israel Institute of Technology, Haifa 3200003, Israel*

*[2]GlobalFoundries Fab1 LLC & Co. KG, 01109 Dresden, Germany*

*[†]These authors contributed equally to this work.*

*[*]E-mail: eilamy@technion.ac.il*

## Abstract

Ferroelectric field-effect transistors (FeFETs) are promising candidates for nonvolatile memory and neuromorphic computing, but their limited endurance remains a major reliability challenge. Meaningful comparison of FeFET endurance across devices and studies requires measurement methodologies that separate cycling-induced degradation from measurement-induced effects. Here, we show that the extracted endurance depends strongly on the cycling conditions, readout scheme, and pulse parameters. In particular, bipolar readout protocols that probe both low- and high-threshold-voltage states after each cycling interval can substantially inflate the apparent endurance when the parameters are not carefully optimized, yielding values exceeding $10^8$ cycles. For example, reducing the cycling inter-pulse delay by four orders of magnitude increases the *apparent* endurance by approximately four orders of magnitude, while the cycling-pulse amplitude likewise exerts a strong influence. These results show that non-optimized conditions can either accelerate apparent memory-window closure or artificially extend the extracted endurance. Moreover, tracking the evolution of the full transfer characteristics, rather than relying on a single readout metric, enables a more reliable assessment of endurance by resolving both threshold-voltage shifts and subthreshold-swing degradation. Overall, this work provides an experimental framework for separating measurement artifacts from endurance degradation and for establishing reliable benchmarks for $HfO_x$-based FeFETs.

# 1. Introduction

The discovery of ferroelectricity in doped $HfO_2$ has opened new frontiers in scalable memory technologies,[1,2] with ferroelectric field-effect transistors (FeFETs) emerging as a particularly promising device implementation.[3–6] FeFETs employing a Si-doped $HfO_2$ layer in the oxide stack are compatible with advanced complementary metal-oxide-semiconductor (CMOS) technology, with strong potential for nonvolatile memory, neuromorphic applications and neural network accelerators.[4,7,8] Recent demonstrations of FeFET-based NAND flash and ferroelectric VNAND have further expanded the scope of $HfO_2$-based ferroelectrics toward high-density storage and vertically integrated memory architectures.[3,5,9] Their key advantages include fast access,[6,10] low power consumption, low cost, high integration density, and inherent non-volatility.[11,12]

Despite their promise, ferroelectric $HfO_2$ FeFETs with a $SiO_2$ interfacial layer remain strongly affected by charge trapping at the $SiO_2$:$HfO_2$ interface.[13,14] This issue is a major reliability concern during repeated program-erase cycling because it reduces endurance[15,16] and limits the practical integration of FeFET-based memory devices.[17]

The extensive literature on $HfO_2$-based FeFET endurance provides an important basis for comparing different device structures, material stacks, and fabrication technologies. However, such comparisons require careful consideration of the measurement methodology, since endurance is commonly evaluated using different combinations of cycling pulse amplitude and width, readout scheme, and the method used to define the memory window (MW). Several studies have reported that the extracted FeFET memory window and endurance depend on specific measurement conditions, such as pulse timing and read delay.[18–20] However, a comprehensive, in-depth investigation of readout scheme, cycling amplitude and scheme, and memory-window metric together with a practical framework for validating the extracted values is still lacking. Distinguishing actual device reliability from potential measurement-related effects is therefore essential for assessing FeFET cycling capability and enabling fair comparisons across studies.

Figure 1 schematically illustrates the FeFET endurance behavior considered in this work, with insets showing the device state at key endurance phases, including trap charging near the $SiO_2$:$HfO_2$ interface and within the $HfO_2$ layer.[13,14] At the beginning of cycling the FeFET exhibits two well-separated threshold voltage states, low $V_T$ (LVT) and high $V_T$ (HVT) that correspond to opposite ferroelectric polarization orientations and thereby enable memory operation. As cycling proceeds, the MW may follow the distinct evolution paths illustrated in regions (1) and (2) of Figure 1. The solid curves in region (1) represent an apparent MW closure associated with incomplete switching. The mixed orientation of the polarization arrows in the inset illustrates partial domain switching caused by insufficient charge detrapping, which creates an electrostatic field that hinders full domain reversal[18,21]. In addition to partial switching, the trapped electrons cause LVT to increase while hole trapping during the negative pulses may contribute to the decrease in HVT. The effect of charge trapping during program and erase pulses is further illustrated by the band diagrams in Section S1 (Supporting Information). Consequently, because partial domain switching does not reflect full FeFET degradation, the extracted endurance metrics can be unreliable, showing an artificially high or low endurance compared to the result of device degradation only. The dashed curve in region (2) illustrates a regime in which both LVT and HVT shift upward, consistent with increased electron trapping in the oxide referred to as device degradation.[19,22] This schematic illustrates the need for a measurement methodology capable of distinguishing true device degradation from artifacts introduced by unoptimized testing conditions.

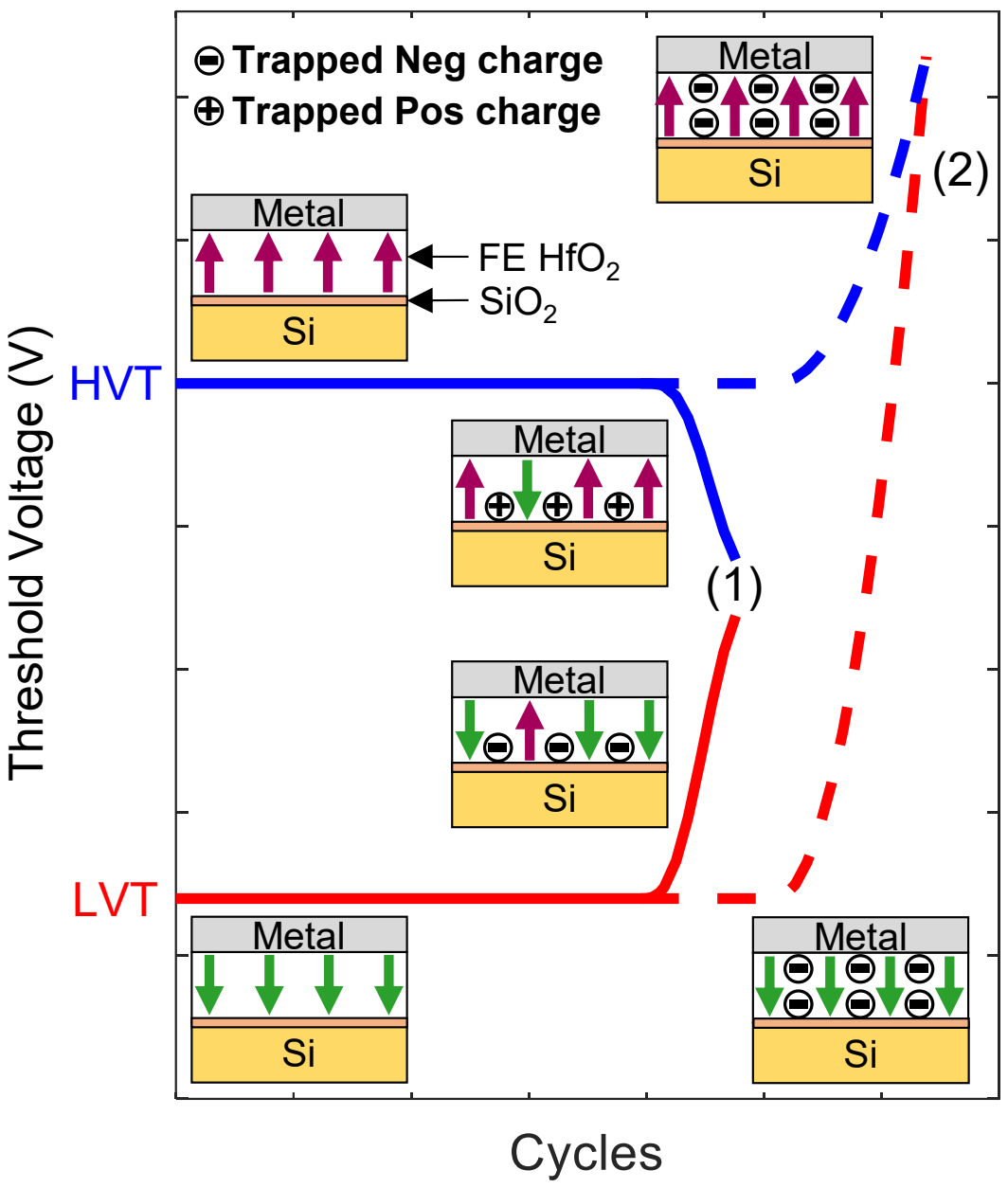

Figure 1. Schematic illustration of the endurance behavior, showing the evolution of the low and high $V_T$ states, LVT and HVT, during program-erase cycling. $V_T$ values are extracted from transfer characteristic measurements performed at logarithmically spaced cycle counts. The insets depict the FeFET state at representative stages of the measurement with green and purple arrows indicating ferroelectric polarization pointing downward in the programmed state and upward in the erased state, respectively. The insets also show traps located either near the $SiO_2$:$HfO_2$ interface or deeper in the $HfO_2$ layer. Circled minus and plus signs indicate negative and positive trapped charge, respectively. Region (1) illustrates memory window (MW) closure along the solid curves, caused by an increase in LVT due to electron trapping and partial polarization switching, together with a decrease in HVT due to hole trapping and partial switching. Region (2) illustrates MW closure along the dashed curves, where both HVT and LVT increase as a result of device degradation, including increased trapped electron concentration in the oxide.

In this work, we systematically investigate how specific cycling schemes and readout conditions govern extracted FeFET endurance. In particular, we compare bipolar readouts (BR) that sample both LVT and HVT states within each cycle against unipolar readouts (UR). While both approaches capture endurance under optimized parameters, unoptimized conditions introduce a dependence on the chosen readout scheme. For bipolar readout under non-ideal conditions, the evolution of the memory window is similar to optimized behavior as seen in Region 2 of Figure 1, making it hard to identify whether parameters are optimized. However, under these non-optimized conditions, the results yield an overestimated endurance that far exceeds the cycle count over which the FeFET reliably maintains a MW. Conversely, unipolar readout exhibits rapid memory window closure under non-ideal conditions as shown in Region 1 of Figure 1. This sharp closure serves as a clear diagnostic indicator that measurement parameters are unoptimized. Using a non-ideal bipolar measurement scheme, we show that varying the inter-pulse delay by four orders of magnitude leads to a corresponding four orders of magnitude variation in cycle count, while pulse amplitude also substantially alters the results. We demonstrate the necessity of these optimized parameters when comparing different device architectures, specifically evaluating bulk versus triple-well FeFETs. In addition to tracking the evolution of LVT and HVT during cycling, we analyze the $I_{\mathrm{D}}$-$V_{\mathrm{GS}}$ characteristics including $V_{\mathrm{T}}$ shifts and subthreshold swing degradation, to determine whether the reported endurance reflects the actual cycling capability of the device.

# 2. Results and Discussion

## 2.1. Endurance Measurement Framework

Figure 2 illustrates the various endurance measurement schemes used in this study. Each measurement scheme consists of a cycling phase, where electrical stress pulses are applied, followed by a transfer characteristic readout used to extract $V_{\mathrm{T}}$. Further details regarding the measurement setup and transfer characteristic analysis are provided in the Methods section and Section S2 (Supporting Information).

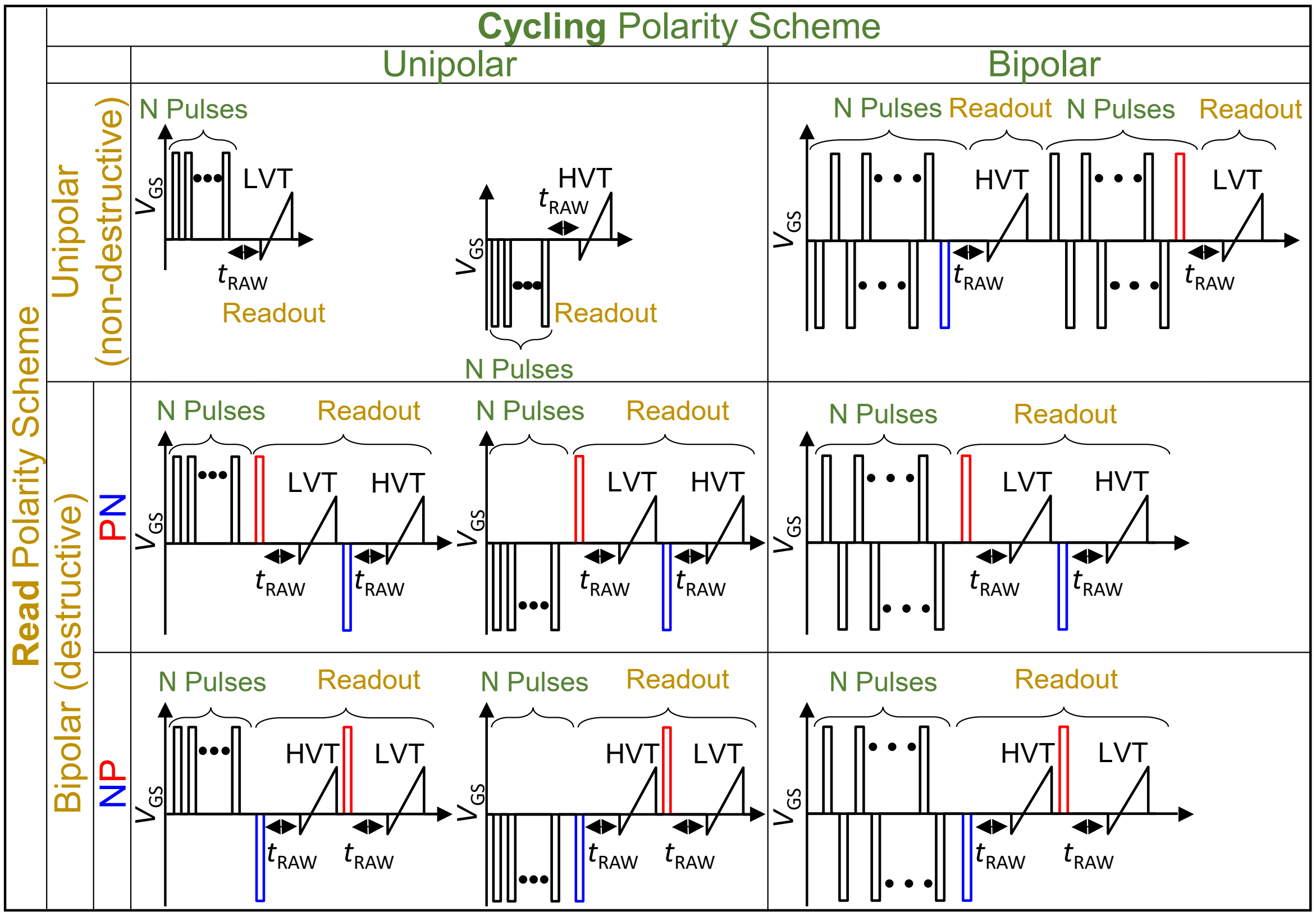

Figure 2. Systematic comparison of FeFET endurance measurement schemes for reliability assessment and diagnosis of charge-trapping and polarization-switching effects. Each scheme consists of a cycling phase followed by a transfer characteristic readout to extract $V_T$. The table compares combinations of unipolar and bipolar cycling pulses with either a non-destructive unipolar readout sequence or a destructive bipolar readout sequence. In unipolar cycling, only pulses of a single polarity are applied, either positive or negative. In bipolar cycling, opposite polarity pulses are applied sequentially, either negative-positive or positive-negative. For the non-destructive readout, only one memory state is measured in each iteration, LVT after a program pulse, or HVT after an erase pulse. For the destructive readout, both HVT and LVT are measured by applying additional initialization pulses to reverse the polarization before the second $I_D$-$V_{GS}$ sweep. The bipolar destructive sequence may begin with measuring LVT denoted PN, or with HVT denoted NP. A read-after-write delay ($t_{RAW}$) is inserted between the last pulse and the $I_D$-$V_{GS}$ sweep to allow transient charge detrapping. For bipolar readout, the delay between the readout pulse and cycling pulse is ~100 ms, whereas for non-destructive readout this delay is equal to the cycling inter-pulse delay.

The schemes are classified in the table according to the sequence used during both the cycling and readout phases. In unipolar cycling, only one pulse polarity is repeatedly applied, whereas in bipolar cycling pulses of opposite polarity are applied sequentially, corresponding to repeated switching between the HVT and LVT states. The readout sequence determines whether one or both memory states are measured after each cycling phase. A unipolar readout when only one state is measured is also considered non-destructive since only the state produced by the last cycling pulse is read: LVT after a program pulse or HVT after an erase pulse. In bipolar readout, the $V_T$ values of both states are extracted within the same iteration by applying additional pulses before each $I_D$-$V_{GS}$ sweep. Due to the use of additional switching pulses the measurement is changing the original polarization state and therefore defined as destructive. The notation PN or NP indicates whether LVT or HVT is read first, respectively. Accordingly, BW-UR and BW-BR denote bipolar-write cycling followed by unipolar and bipolar readout, respectively. It is also worth noting that unipolar readout does not introduce an extended delay before the final cycling pulse. This differs from the destructive bipolar readout, in which a delay of ~100 ms precedes each of the two readout pulses, providing additional time for charge detrapping. As will be shown later, both the cycling and the readout conditions have a substantial influence on extracted endurance results.

Figure 3 demonstrates an example of the BW-BR endurance measurement scheme result, in which $V_T$ is extracted after *each* cycling iteration. The LVT and HVT values shown in Figure 3a are extracted from the transfer characteristics shown in Figure 3Figure 3b,c, respectively. The simultaneous increase of both HVT and LVT can be attributed to the accumulation of negative charge in oxide traps due to electron trapping, which increases the flat-band voltage as explained in Section S1 (Supporting Information).[19,22]

Figure 3 also demonstrates the importance of examining the full $I_D$-$V_{GS}$ characteristics during endurance measurements. Beyond the $V_T$ shifts, the curves reveal cycling-induced subthreshold swing (SS) degradation, consistent with increased electrically active trapping near the FeFET channel, as discussed in Section S3 (Supporting Information).[23–25] Conversely, MW closure without corresponding SS degradation suggests that recoverable charge trapping or incomplete polarization switching, rather than irreversible trap generation, dominates the observed behavior.[23,26]

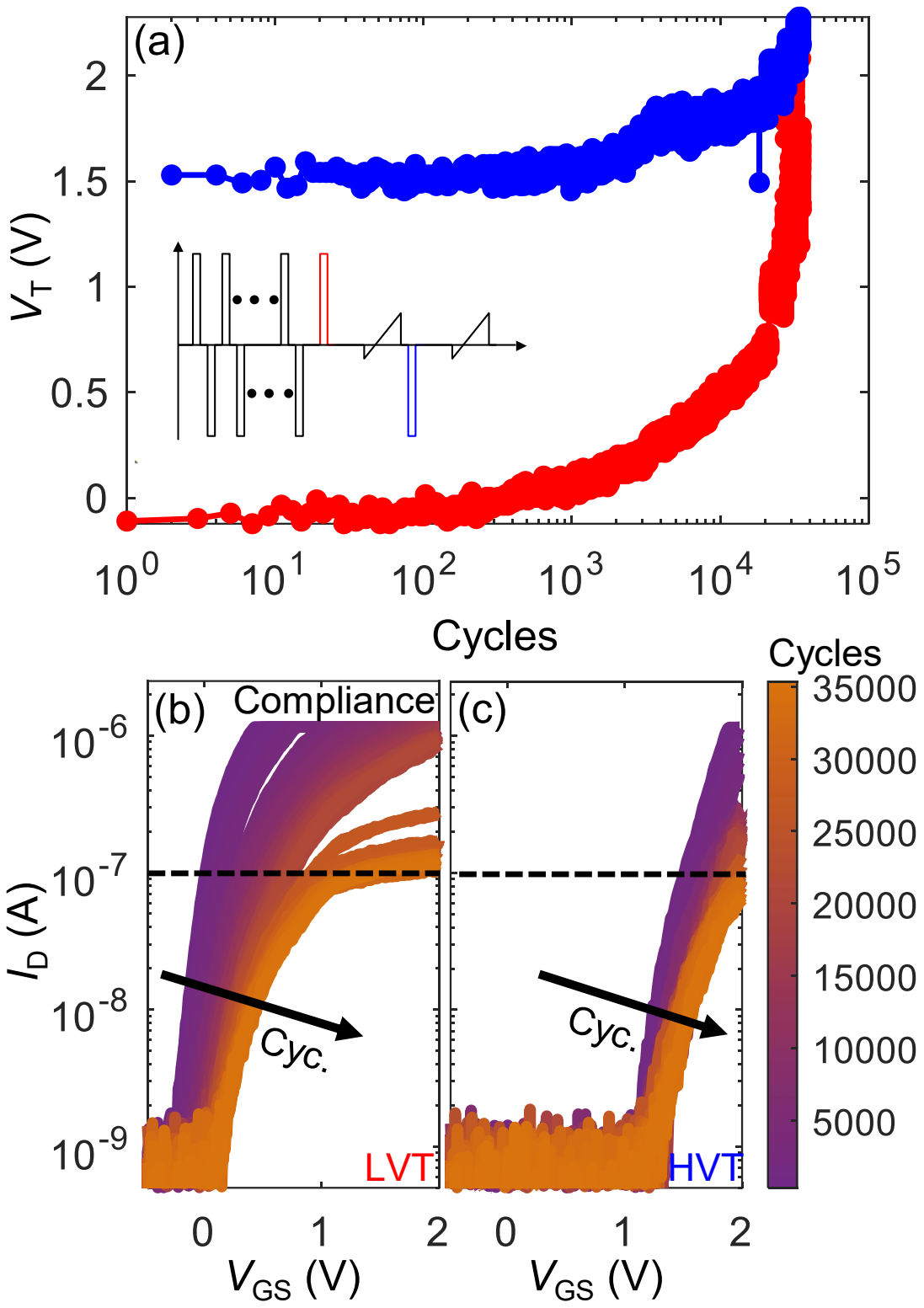

Figure 3. Endurance measurement showing MW closure associated with device degradation extracted from $V_T$ measured after each erase-program cycle. a) Evolution of the LVT and HVT measured during cycling using a bipolar write and bipolar readout scheme, as shown in the inset. The simultaneous upward shift of both states is consistent with device degradation dominated by increased electron trapping in the oxide. b,c) Transfer characteristics used to extract the LVT and HVT values shown in panel (a), respectively. $V_T$ is extracted at $I_D = 10^{-7}$ A, indicated by the dashed horizontal line. The drain current is limited to $I_D = 10^{-6}$ A by the compliance of the measurement setup. The color scale indicates the cycle number, highlighting the progressive shift of the transfer characteristics with cycling.

## 2.2. Apparent Endurance Dependence on Cycling and Readout Schemes

Figure 4 compares five unipolar-write endurance measurement configurations using either unipolar or bipolar readout. Unlike bipolar cycling, unipolar cycling does not repeatedly reverse the ferroelectric polarization states and therefore does not impose the same polarization-switching induced degradation.[25,27] A possible physical origin is the stronger local electrical stress associated with polarization reversal, which may enhance charge trapping and gate-stack degradation. For each configuration, the corresponding $I_D$-$V_{GS}$ characteristics and the extracted MW evolution are shown together with the applied pulse sequence. For unipolar write and unipolar read (UW-UR), shown in Figure 4a–c, the LVT shifts upward with cycling, consistent with accumulated electron trapping, while the HVT shifts downward, consistent with positive charge trapping, as described in Section S1 (Supporting Information). At ~$10^8$ cycles, the threshold voltage measured following the program (PRG) routine exceeds that measured following the erase (ERS) routine which is opposite to the expected effect of ferroelectric polarization. A similar state reversal was previously observed in the same devices using fast $I_D$-$V_{GS}$ measurements, where the short measurement duration limited charge detrapping and caused the extracted $V_T$ after PRG to exceed that after ERS.[28]

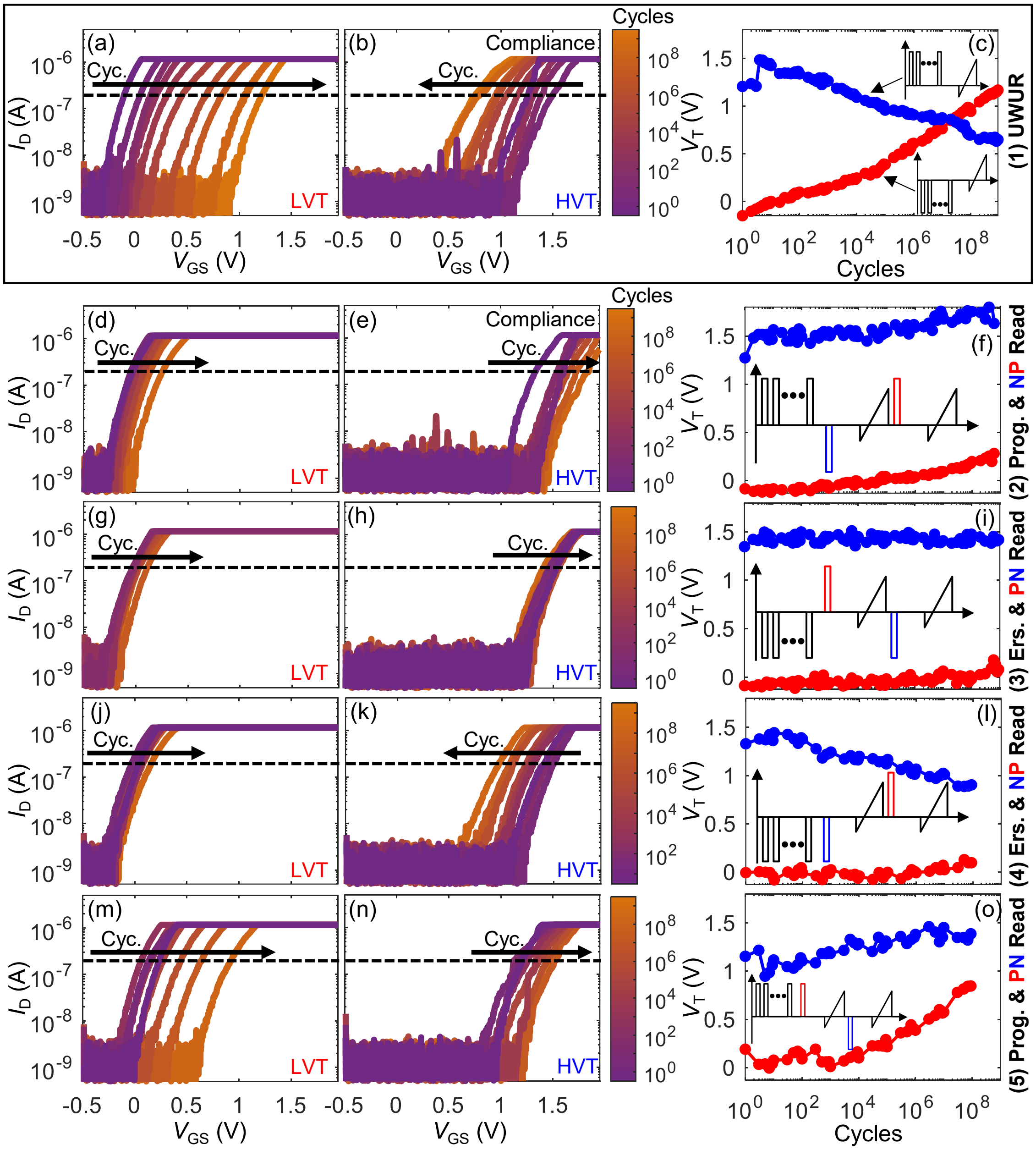

Figure 4. Unipolar cycling scheme comparison for probing the contributions of charge trapping and device degradation. c,f,i,l,o) show the MW evolution during cycling with insets showing the measurement scheme. a,d,g,j,m) and b,e,h,k,n) present the corresponding $I_D$-$V_{GS}$ measurements used to extract LVT and HVT, respectively. a-c) show unipolar write with a non-destructive unipolar read (UW-UR), while (d-o) present unipolar write with a destructive bipolar read (UW-BR). d–f) and m–o) correspond to program cycling with HVT measured first (NP) and with LVT

measured first (PN), respectively, while (g-i) and (j-l) correspond to erase cycling with LVT measured first (PN) and with HVT measured first (NP), respectively. The color scale and arrows in the $I_D$-$V_{GS}$ plots indicate the cycling progression of the transfer characteristics. All measurements were performed on a device with W=L=0.5 μm, using cycling and readout pulses with $V_{P,N}$=±4.5 V, $t_P$,$t_N$,$t_D$=10 μs, and $t_{RAW}$=1 s, where $V_{P,N}$ and $t_{P,N}$ are the voltage and duration of the positive and negative pulses, $t_D$ is the time between cycling pulses and $t_{RAW}$ is the time between the readout initialization pulse and the $I_D$-$V_{GS}$ measurement.

Figure 4d-i show unipolar cycling followed by a bipolar readout whose first pulse has the polarity opposite to that of the cycling pulses: PRG cycling with HVT measured first (NP) in (d-f), and ERS cycling with LVT measured first (PN) in (g-i). In contrast to the large $V_T$ shift observed under UW-UR, the shifts in Figure 4f,i are small because the bipolar readout begins with a pulse of opposite polarity to the cycling pulse, which promotes detrapping before the transfer characteristics are measured. As a result, the extracted $V_T$ is only weakly affected by charge accumulated during cycling. Nevertheless, the transfer characteristics reveal some degradation under positive-pulse cycling: the SS of the curve used for LVT extraction increases from 160 to 220 mV/dec between 10 and $10^8$ cycles, while that of the HVT curve increases from 140 to 235 mV/dec. In comparison, ERS cycling produces only a small SS degradation of approximately 20 mV/dec, observed only in the curve used for LVT extraction. These findings, along with data presented throughout this work, underscore that evaluating SS degradation is essential for understanding true physical device degradation. Neither a threshold voltage shift nor MW closure alone can serve as a definitive indicator of physical deterioration, as apparent MW instability can originate from transient charge trapping or partial polarization switching as demonstrated in Figure 4c.

The two configurations in which the first readout pulse has the same polarity as the cycling pulses are shown in Figure 4j-l for ERS cycling with HVT measured first (NP) and in Figure 4m-o for PRG cycling with LVT measured first (PN). Despite the bipolar readout, Figure 4k,m show a substantial shift in the state measured immediately after cycling. In these configurations, the first readout pulse has the same polarity as the cycling pulses and therefore does not promote detrapping. Even with $t_{RAW}$=1 s, which allows partial relaxation before the $I_D$-$V_{GS}$ measurement, the first measured $V_T$ remains affected by accumulated charge. By contrast, the second state is measured after an intervening opposite-polarity pulse and is therefore less affected by the trapped charge. Overall, the relatively weak degradation observed under unipolar write is consistent with previous studies showing less degradation for unipolar than for bipolar cycling.[22,24,27]

Extending this scheme comparison to bipolar cycling, Figure 5 compares the endurance evolution of FeFETs under non-destructive unipolar readout (BW-UR) versus destructive bipolar readout (BW-BR). For pristine FeFETs, both schemes initially yield similar MW, but their subsequent evolution differs considerably. Unipolar readout exhibits rapid MW closure, whereas bipolar readout artificially extends the measured endurance. This disparity arises from unoptimized measurement conditions that do not allow trapped charge to fully relax between cycling pulses.[18] When the cycling inter-pulse delay, $t_D$, is shorter than the relevant detrapping time constants, residual trapped charge can screen the electric field of the subsequent pulse, reducing its effective field across the ferroelectric layer and thereby preventing complete polarization reversal during cycling. An additional example in Section S4 (Supporting Information) shows an even more abrupt MW closure under unipolar readout when unoptimized cycling conditions are used.

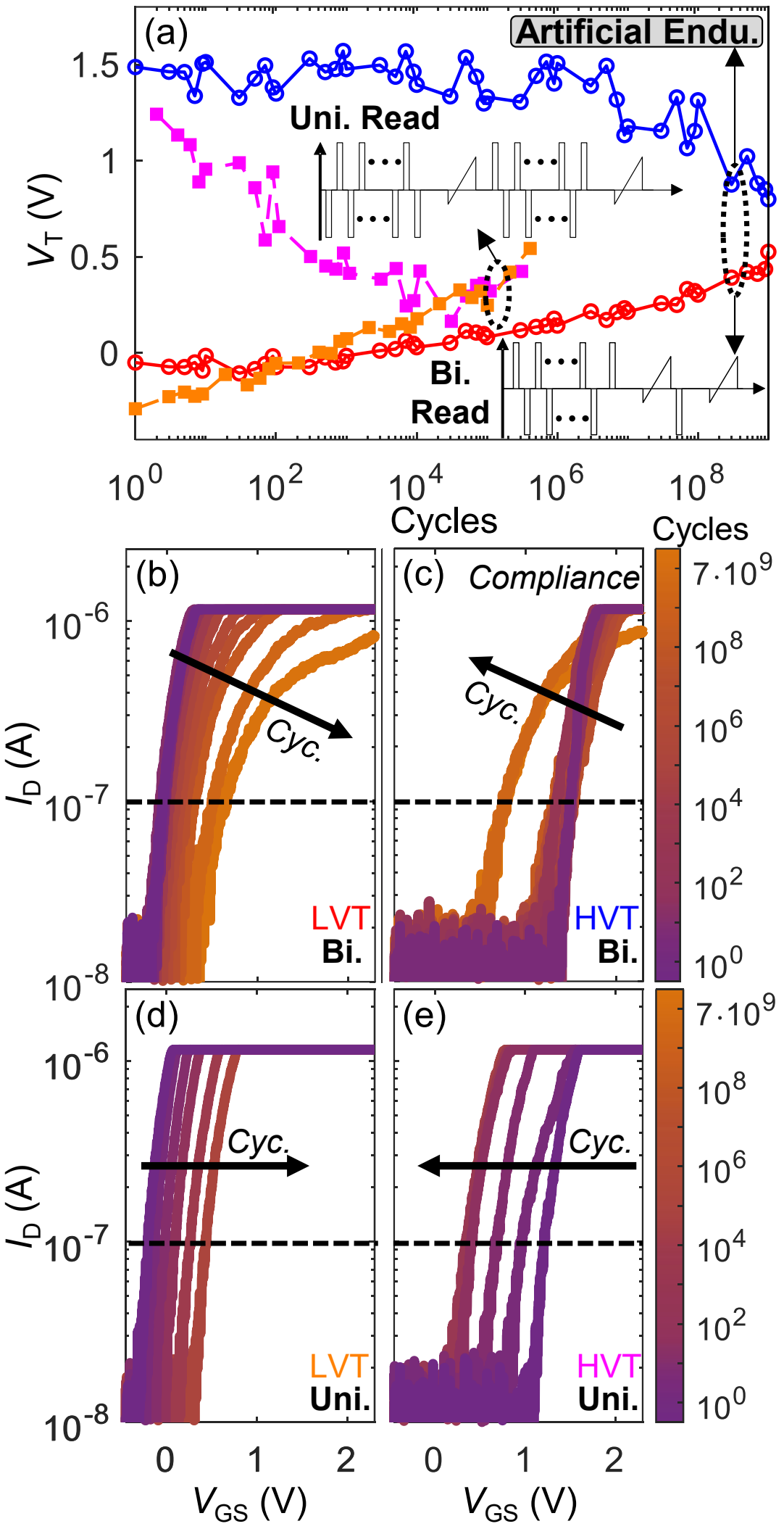

Figure 5. Bipolar readout reveals inflated apparent endurance compared with unipolar readout under identical bipolar write cycling conditions. Both measurements were performed on a FeFET with W=L=0.5 μm under identical conditions of $V_P$=4.5 V, $V_N$=-3.5 V, $t_D$=1μs, and $t_{RAW}$=3 s. a) MW evolution during cycling for the non-destructive unipolar readout (orange and magenta) and destructive bipolar readout (red and blue) schemes, with the corresponding measurement sequences shown in the insets. The bipolar readout exhibits artificially prolonged apparent endurance. b,c) $I_D$-$V_{GS}$ transfer characteristics measured using bipolar readout, showing degradation, particularly after $10^8$ cycles. d,e) Corresponding $I_D$-$V_{GS}$ transfer characteristics measured using unipolar readout, showing only minor changes in SS over the same cycling range.

Figure 6a schematically illustrates BW-BR cycling under unoptimized measurement conditions. The opposite-polarity pulse in the bipolar readout sequence, together with the extended $t_{RAW}$, promotes charge detrapping. Therefore, the first cycling pulses after each readout phase (green) fully reverse the polarization.

However, unoptimized cycling conditions, such as $t_D$ shorter than the relevant detrapping time constants or insufficient cycling-pulse amplitude, can prevent complete polarization reversal. The trapped charge does not fully relax during cycling and between consecutive pulses and progressively accumulates.[19]

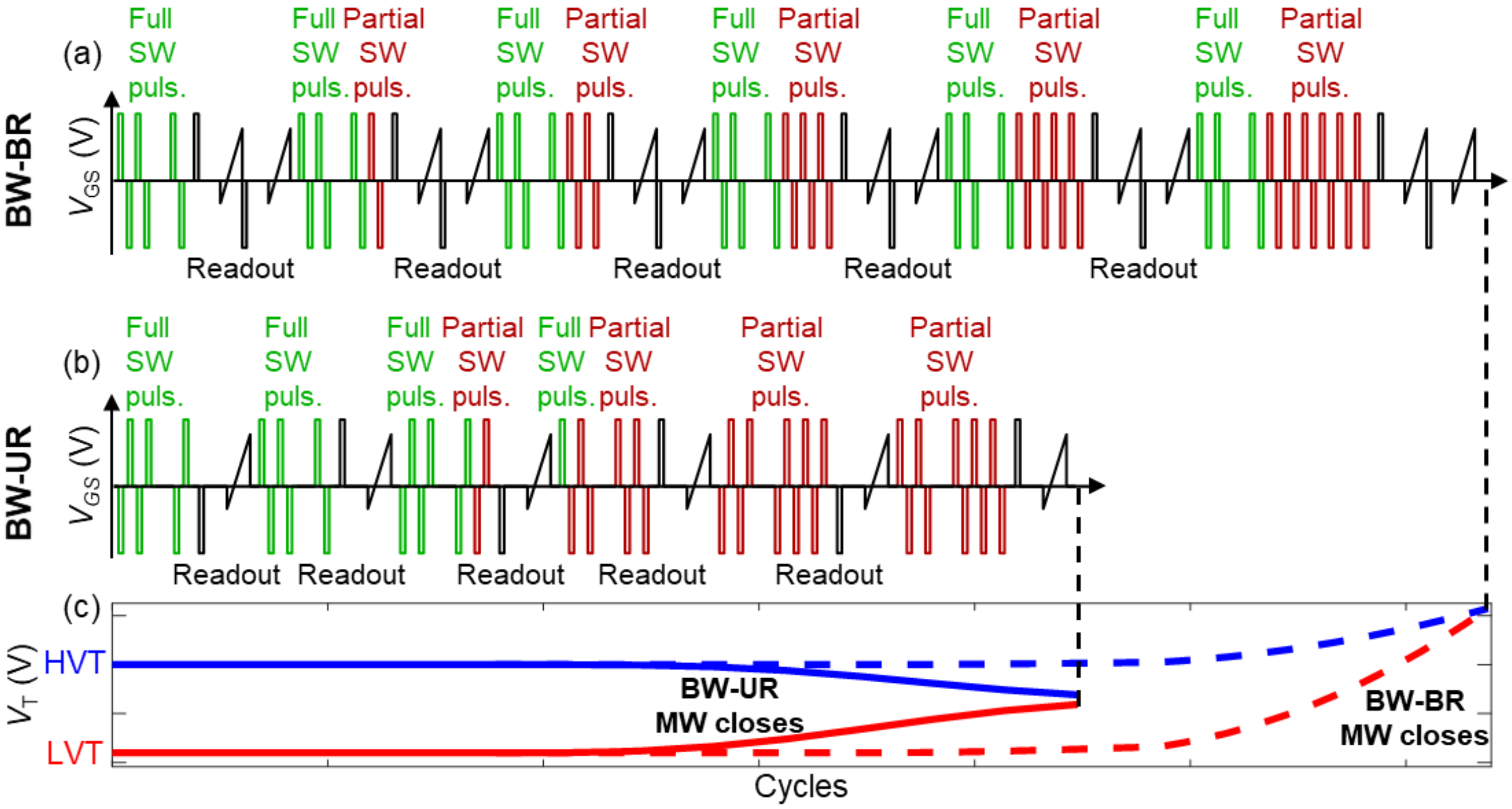

Figure 6. Schematic explanation of the different endurance behavior observed with BW-BR and BW-UR under incomplete polarization switching during cycling. a) Gate pulse sequence and readout sweeps applied during BW-BR measurements. b) Corresponding sequence for BW-UR measurements. Pulses that induce full polarization switching are shown in green, whereas pulses that induce only partial switching are shown in red. c) Schematic evolution of LVT and HVT with cycling for the BW-UR and BW-BR schemes. The vertical dashed lines indicate the cycle numbers at which the MW closes in each measurement scheme.

The residual charge screens the gate field, such that the subsequent pulses (red) induce only partial polarization reversal. The bipolar readout pulses, however, still fully switch it. Counting these partially switching events as equivalent cycling therefore overestimates the number of effective switching cycles sustained by the device. The reported endurance, expressed as the total cycling-pulse count, is consequently artificially high. In contrast, the BW-UR scheme in Figure 6b exposes this effect. Because the unipolar readout sequence does not include an opposite-polarity pulse, it provides less charge detrapping. The residual charge therefore persists and increasingly suppresses polarization reversal during cycling, causing HVT and LVT to converge and the memory window to close. Importantly, this memory-window closure does not itself indicate irreversible structural degradation, rather, it reveals that the cycling pulses no longer fully switch the ferroelectric. The minimal SS degradation under unipolar readout in Figure 5d,e compared with Figure 5b,c supports this interpretation. Conventional BW-BR tests[26,29,30] can therefore conceal incompatible cycling conditions, whereas unipolar readout serves as a critical diagnostic tool: the convergence of HVT and LVT, distinct from the degradation behavior in Figure 3 is consistent with incomplete polarization switching during cycling.

BW-BR was also evaluated using PN and NP readout sequences, in which LVT and HVT are measured first, respectively, as shown in Section S5 (Supporting Information). Under the investigated conditions, no significant difference was observed between the two sequences, indicating that sufficient trapping and detrapping occurred to minimize the influence of the readout order.

Beyond the applied pulse sequence, endurance extraction also depends on the metric used to quantify state separation. In this work, endurance is primarily presented through the evolution of LVT and HVT during cycling. However, the two memory states can alternatively be evaluated using the drain current $I_D$ at a fixed $V_{GS}$. In this approach, the current is extracted at a selected $V_{GS}$ value from the transfer characteristics of the programmed and erased states.[31,32] Figure 7 compares two representations of the same BW–BR endurance measurement: the $V_T$-based memory-window evolution in Figure 7a and the current-based state separation in Figure 7b.

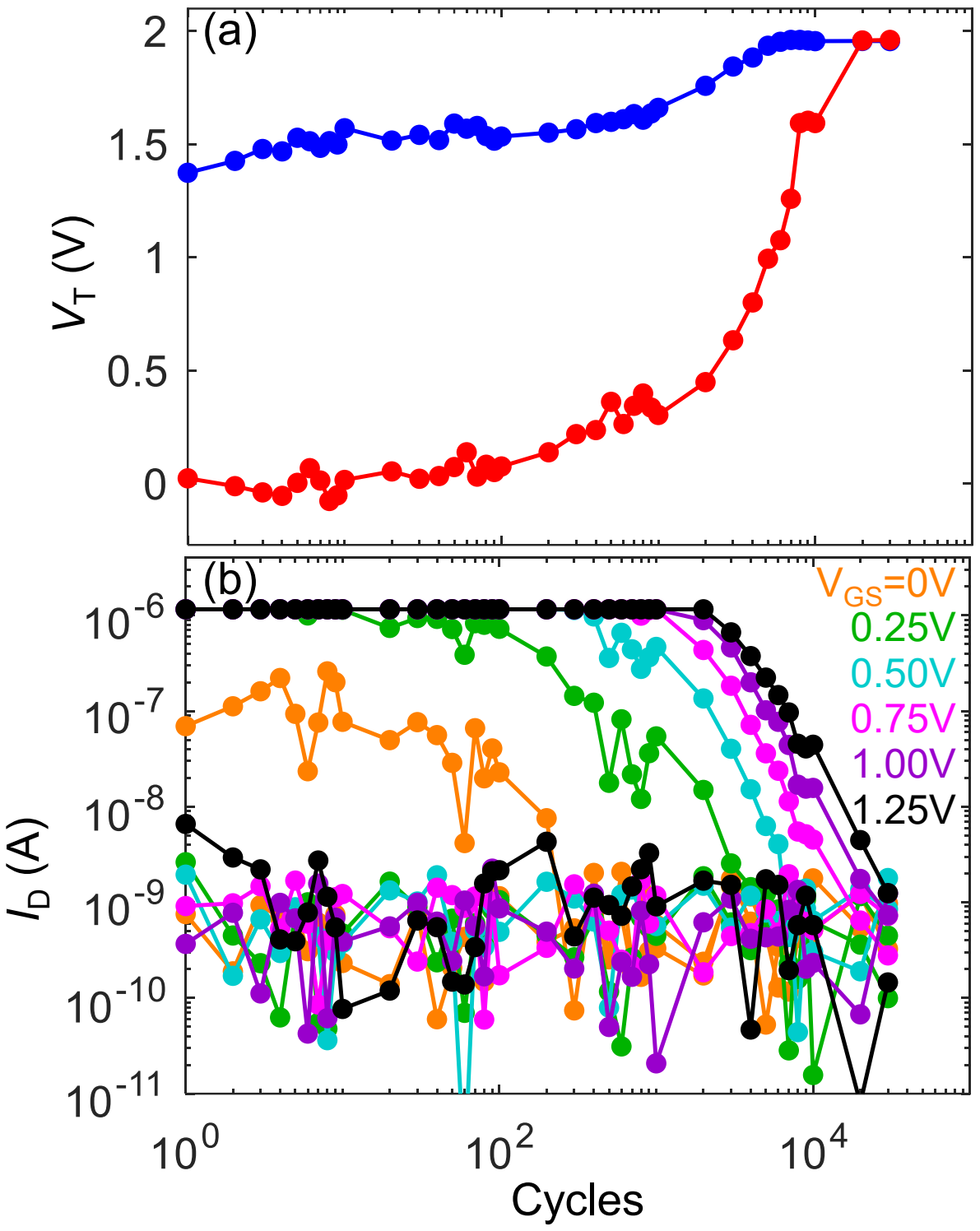

Figure 7. Current-based endurance extraction depends strongly on the selected sampling $V_{GS}$. The same BW-BR endurance measurement is evaluated using $V_T$-based and $I_D$ -based MW extraction. a) $V_T$-based MW evolution using the same bulk-device measurement shown in Figure 3. b) Corresponding MW extracted from the same $I_D$-$V_{GS}$ by evaluating the drain current at fixed $V_{GS}$ values. Different colors indicate the $V_{GS}$ values used for the current based extraction, as shown in the legend. The extracted current values are limited by the measurement compliance of $I_D=10^{-6}$A.

The $V_{GS}$ value used to sample the drain current is indicated by color and ranges from $V_{GS}=0$ to 1.25 V. The extracted degradation trend depends strongly on this choice. For example, at $V_{GS}=0$V the current state separation appears to vanish after approximately $10^2$ cycles, whereas for $V_{GS}=1.25$ V it persists up to approximately $10^4$ cycles. Therefore, presenting endurance in terms of current state separation introduces an additional measurement-dependent parameter, namely the selected sampling voltage, which can strongly influence the reported endurance. Additionally, because $I_D$-$V_{GS}$ measurements span several orders of magnitude in current, measurement systems may change their current range and accuracy during the sweep, or may reach current compliance. This can further affect the apparent MW extracted from $\Delta I_D$, for example by causing the MW width to be underestimated when the measured current is limited by compliance.

## 2.3. Unoptimized Cycling Inter-Pulse Delay and Voltage Inflate Endurance

Figure 8 compares BW-BR endurance measurements performed on the same device structure under otherwise identical conditions, but with different cycling inter-pulse delays ($t_D$). As $t_D$ decreases, the cycle count required for the MW to reach 50% of its initial value increases. Phadke et al. found that increasing the inter-pulse delay during bipolar stress preserved more of the switched charge measured by a subsequent positive pulse.[18] In our measurement, the apparent artificial improvement in endurance originates from accumulated trapped charge, which cannot fully detrap when $t_D$ is too short. The remaining trapped charge shifts the device $V_T$, screens part of the electric field applied across the gate stack, and makes complete polarization switching more difficult during subsequent cycling pulses.[18,21] Because less polarization is reversed per cycle, the number of effective switching events is reduced relative to the nominal cycle count, thereby artificially inflating the extracted endurance. Further evidence of the artificially extended endurance is provided by the LVT evolution in Figure 8a. Although the number of cycling pulses between consecutive measurements increases exponentially, LVT changes approximately linearly with the number of readout events shown on the upper x-axis, consistent with the mechanism illustrated in Figure 6a. Consequently, each cycling block produces a limited and nearly constant change in MW despite containing progressively more pulses. Thus, the nominal cycle count substantially exceeds the number of effective switching events, thereby inflating the apparent endurance.

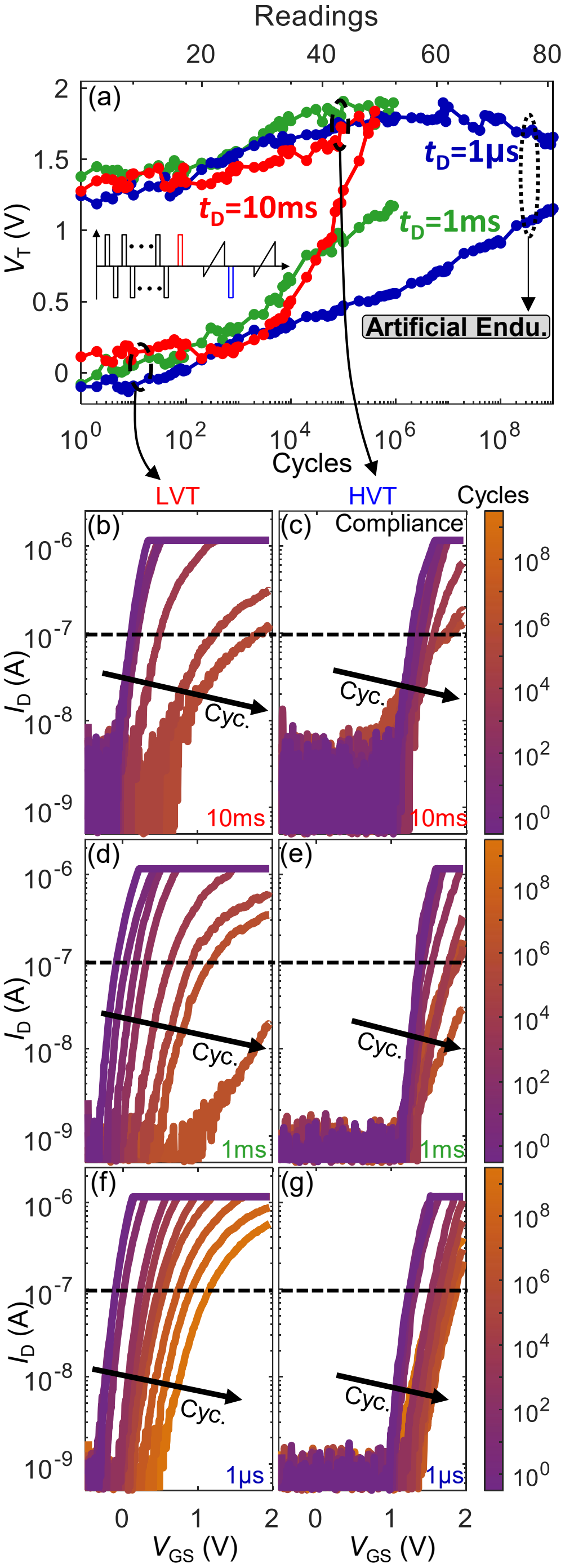

Figure 8. BW-BR measurements show a systematic decrease in apparent endurance with increasing cycling inter-pulse delay. All measurements were performed on the same triple-well (TW) FeFET with W=L=0.5 μm under identical conditions of $V_P$=4.5 V, $V_N$=−4.8 V, $t_{RAW}$=3 s, and triangular cycling pulses with $t_{R,F}$=50 ns for all $t_D$ conditions. In panel (a) the extracted LVT and HVT are shown as a function of cycling for $t_D$=10ms (red), $t_D$=1ms (green) and $t_D$=1μs (blue). The apparent endurance increases as $t_D$ decreases, with the $t_D$=1μs condition giving an artificially long endurance, as indicated in the plot. The corresponding $I_D$-$V_{GS}$ measurements for $t_D$=10ms, 1ms, and 1μs are shown in panels (b,c), (d,e), and (f,g), respectively. In each row, the left and right panels show the transfer characteristics used to extract LVT and HVT, respectively, and the color scale indicates the cycle number.

The corresponding $I_D$-$V_{GS}$ in Figure 8Figure 8b–g further support the interpretation that as $t_D$ decreases the fraction of partially switching pulses increases. Consistently, SS degradation appears after fewer cycles when $t_D$ is increased. In Figure 8Figure 8f,g, measured with $t_D$=1μs, only a relatively small SS degradation is observed even after $10^8$ cycles. By contrast, stronger SS degradation is already visible after fewer cycles for longer delays, as shown in Figure 8Figure 8d,e for $t_D$=1ms and in Figure 8Figure 8b,c for $t_D$=10ms. More generally, these results highlight the importance of allowing sufficient detrapping time in endurance measurements, so that the extracted endurance reflects irreversible degradation rather than predominantly accumulated charge trapping. This consideration is especially relevant for measurement schemes using short or zero inter-pulse delays.[32–34] A similar caution applies to endurance results obtained at low temperature, since lower temperature can increase the charge-detrapping time compared with room temperature measurements.[28,35] It should also be noted that a previous study reported the opposite dependence of extracted endurance on $t_D$, with longer delays leading to slower degradation.[20] This difference does not necessarily contradict our findings, but may instead arise from the different pulse conditions used in that study, where the negative pulse was considerably stronger than the positive pulse ($V_N$=-6V, $V_P$=4V). Under such asymmetric conditions, the negative cycling pulse may itself promote significant detrapping. Therefore, when $t_D$ is reduced and less detrapping occurs during the inter-pulse delay, more trapped charge may remain available for detrapping during the subsequent negative pulse, potentially accelerating degradation.

In addition to delay parameters ($t_D$, $t_{RAW}$), insufficient cycling pulse amplitude similarly suppresses full polarization switching,[36] reducing per-cycle FeFET fatigue and artificially extending apparent endurance. Figure 9 evaluates this effect across identical FeFETs as a function of the erase voltage ($V_N$). For $V_N$=-3.5 V, the MW closes within ~$10^4$ cycles via symmetric HVT and LVT convergence, accompanied by negligible SS degradation in Figure 9d,e. This behavior supports the interpretation that MW closure at lower amplitudes is dominated by partial switching and recoverable charge trapping rather than device wearout. Conversely, at $V_N$=-4 V, full polarization switching is sustained, leading to the expected electron-trapping-induced LVT upward shift shown in Figure 9a and pronounced SS degradation in Figure 9b,c, retaining ~50% of its initial MW beyond $10^4$ cycles. These results suggest that even when the delay times are properly selected for the measured device, the cycling pulse amplitude can still strongly affect the extracted endurance. This includes cases where at low cycling count the pulses appear to be sufficient to fully open the MW.

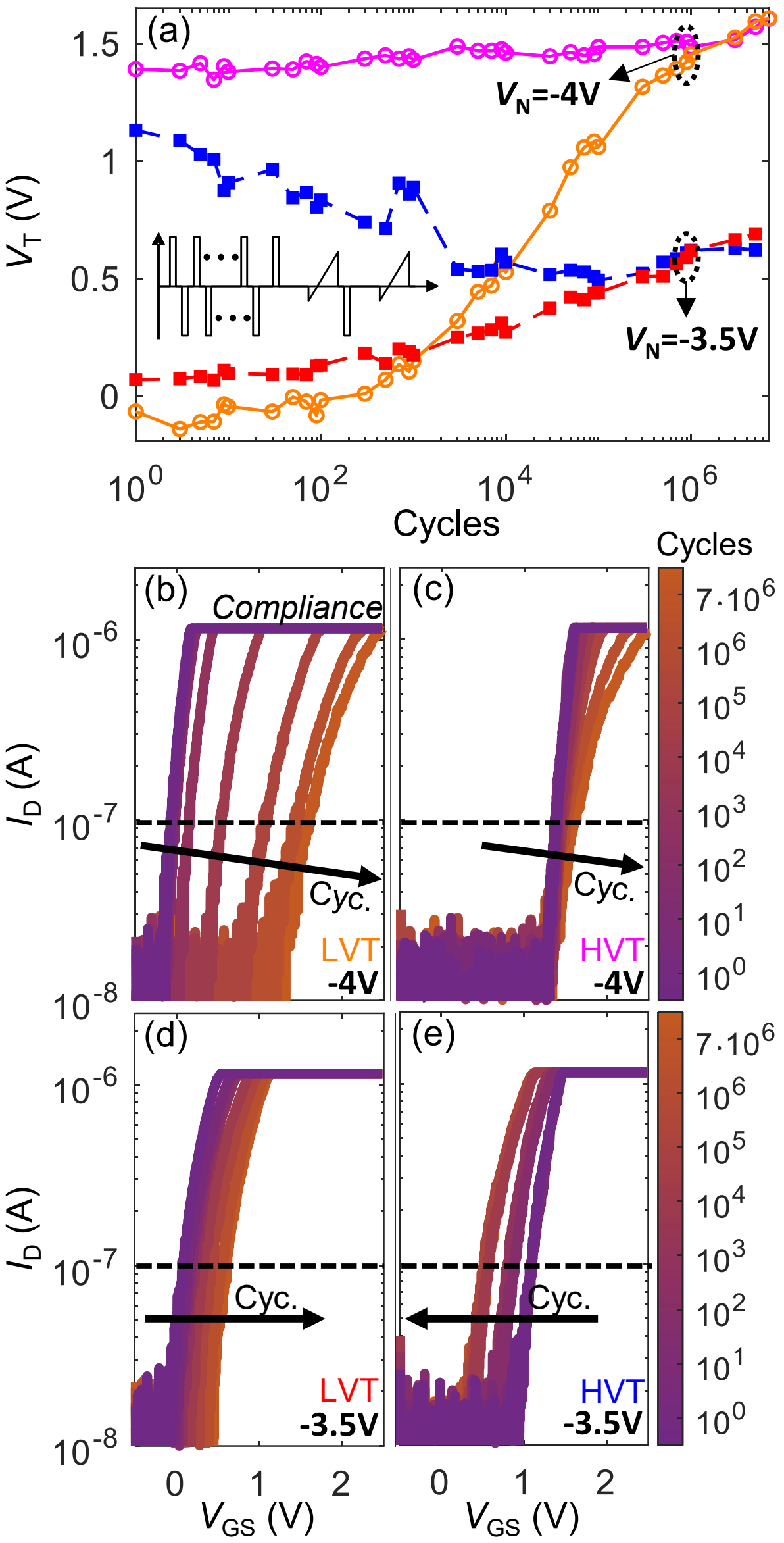

Figure 9. Apparent endurance dependence on the negative erase cycling-pulse voltage in BW-BR measurements. Both measurements were performed on FeFETs with W=L=1 μm, using $V_P$=4.5 V and $t_{RAW}$=3s. a) Evolution of LVT and HVT during cycling for $V_N$=-4V and $V_N$=-3.5V, shown by circles and squares, respectively. The corresponding BW-BR measurement scheme is shown in the inset. b,c) $I_D$-$V_{GS}$ used to extract LVT and HVT, respectively, for $V_N$=-4V, showing SS degradation with cycling. d,e) Corresponding $I_D$-$V_{GS}$ for $V_N$=-3.5V, showing no clear SS degradation over the measured cycling range. The dashed horizontal lines indicate the $I_D$ level used for $V_T$ extraction, and the arrows indicate cycling progression.

A further example of the importance of cycling pulse timing and voltage is presented in Section S6 (Supporting Information). Two measurements performed using triangular cycling pulses with different slopes yield different apparent endurance values. Unlike the cycling pulses typically used in this work, which include a constant voltage portion, the effective strength of a triangular pulse depends directly on its rise and fall times.

## 2.4. Endurance Benchmarking

Examining the measurement conditions in general and $t_D$ in particular used for FeFET endurance characterization is especially important when comparing different device structures. The importance of this consideration is demonstrated in Figure 10 for TW and bulk FeFETs fabricated using the same technology and dimensions and measured under the same electrical conditions. Although the TW device appears to exhibit higher endurance, this apparent improvement is probably attributed to its longer charge detrapping time compared with the bulk device. As a result, the selected $t_D$ is sufficient to allow detrapping and complete polarization switching in the bulk device, but not in the TW device, where the larger amount of trapped charge interferes with complete switching during cycling.[18]

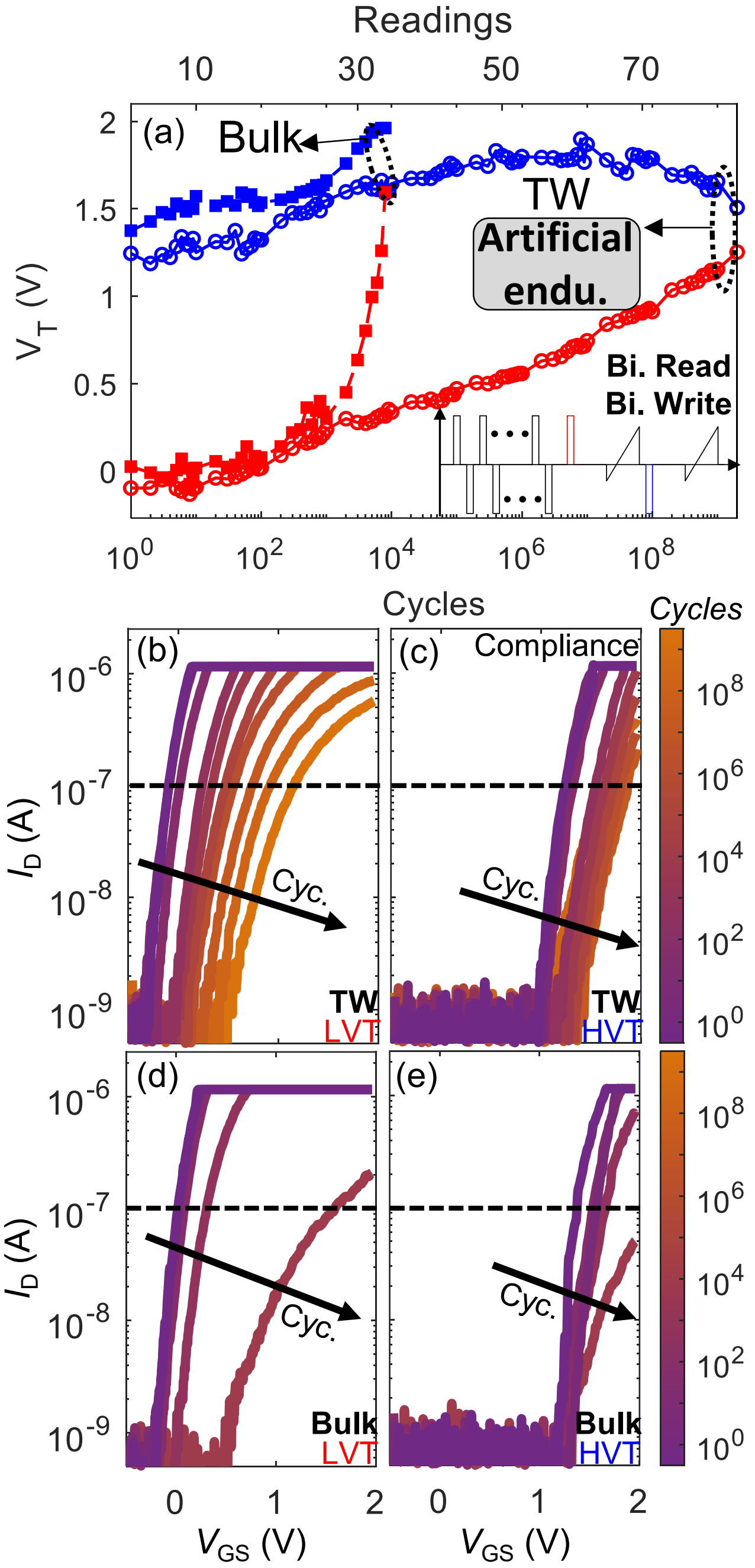

Figure 10. Comparison of endurance measurements under identical conditions reveals an artificially higher apparent endurance for TW than for bulk FeFETs. Both measurements were performed on devices with W=L=0.5μm fabricated using the same 28 nm technology, under identical conditions of $V_P$=4.5V, $V_N$=-4.8V, $t_D$=1μs, and $t_{RAW}$=3s. a) Evolution of LVT and HVT during endurance cycling for the bulk and TW devices, measured using BW-BR scheme shown in the inset. The bottom x-axis shows the number of bipolar cycling pulses, while the top x-axis shows the number of readout phases. b,c) show TW device transfer characteristics and (d,e) for bulk device used to extract LVT and HVT, respectively. The color scale indicates the cycle number, and the arrows indicate the progression of the transfer characteristics with cycling.

Analogous to the behavior in the TW architecture, FeFETs employing non-$SiO_2$ interfacial layers (IL), or operating without an IL, exhibit superior endurance capabilities.[16,37,38] Nevertheless, as demonstrated by the contrast in detrapping behavior between our bulk and TW devices, benchmarking different device structures or gate stacks must account for altered charge dynamics to ensure valid endurance extractions.

Table 1 summarizes the relevant endurance measurement conditions together with the common approaches used to configure these parameters in previous studies. The potential artifacts that may result from improper configuration of these conditions are also listed, and in many cases, they overlap with commonly used measurement practices. To confirm that the extracted endurance is valid and to enable fair comparison between results reported in different studies, we recommend how these parameters should be set, validated, or swept. First, the BW-UR scheme serves as an effective diagnostic benchmark, where rapid MW closure driven by simultaneous LVT elevation and HVT reduction indicates measurement artifacts from incompatible cycling parameters rather than device degradation. Second, the cycling inter-pulse delay and cycling voltages should be swept to evaluate their influence and relate the observed behavior to charge-trapping effects. Third, a given set of measurement conditions should not necessarily be kept unchanged when comparing different device structures, due to possible differences in both polarization response and charge-trapping dynamics. Finally, SS should be monitored as a complementary indicator, since an increase in SS is consistent with increased electrically active near-channel trapping and can therefore support the identification of degradation-related MW closure.

| **Validation Factor** | **Common Practice** | **Potential Artifact** | **Recommended Validation** |
| --- | --- | --- | --- |
| Endurance Scheme | Bipolar write bipolar read (destructive BW-BR) [25,30,39,40] | Destructive readout masks partial switching during cycling | **Compare BW-BR vs BW-UR** (destructive vs nondestructive read) |
| Inter-pulse delay, $t_D$ | Single $t_D$<br>$t_D < t_{detrap}$ or not reported [31–33,41] | Short $t_D$ causes incomplete detrapping and partial polarization switching during cycling. The longer delay before destructive readout allows recovery, giving an apparently full MW | **Sweep $t_D$**<br>Compare BW-BR vs. BW-UR |
| Cycling Bias, $V_{P,N}$ | Single bias condition [31,39,42] | Low $V_P/V_N$: Partial polarization switching during cycling; MW may appear closed or recovered depending on read conditions | Sweep $V_P/V_N$<br>Validate scheme and $t_D$ |
| $I_D$-$V_{GS}$ | MW vs cycling only<br>$I_D$-$V_{GS}$, SS unreported [39,43] | $V_T$ shift without SS degradation | Track SS and $V_T$ shift |
| Temperature | RT & cryogenic T [30,44,45] | Low T slows detrap; longer $t_D$ may be required to avoid incomplete switching (see $t_D$ row) | Validate $t_D$(T)<br>Validate switching during cycling |
| Device structure | Si:$SiO_2$:FE [26,40,46]<br>Oxide channel FeFET [47–49] | Stack-dependent detrapping and structure-dependent switching mechanisms | Use structure-specific measurement conditions for fair benchmarking |

Table 1. Summary of validation checks for reliable FeFET endurance benchmarking. For each validation factor, representative approaches reported in prior studies are listed together with potential measurement artifacts that may arise when the corresponding condition is not adequately optimized or validated. The recommended validation indicates how each factor should be assessed or optimized to enable reliable endurance extraction and comparison across studies and device structures.

## 3. Conclusions

Although FeFETs are promising candidates for non-volatile memories and neuromorphic computing, limited endurance remains a primary bottleneck to their commercial adoption. While extensive literature addresses FeFET reliability, this work demonstrates that cross-study comparisons are often limited by strong dependence on measurement schemes and operating conditions. Specifically, parameters such as the cycling inter-pulse delay and pulse amplitude dictate charge-detrapping kinetics and the degree of polarization switching per cycle. When these parameters are inadequately configured for a given device architecture, partial polarization switching can artificially inflate the apparent endurance, masking the underlying device reliability.

The choice of readout scheme is also critical for accurately extracting device endurance. Destructive bipolar readout, where both LVT and HVT are sensed after each cycling phase, promotes substantial charge detrapping due to the additional opposite-polarity pulse and extended readout delays. Under non-optimized cycling parameters, this detrapping masks partial polarization switching during cycling and yields artificially extended endurance metrics. In contrast, non-destructive unipolar readout senses only the polarization state generated by the preceding cycling pulse, serving as a sensitive diagnostic tool where rapid MW collapse directly exposes incompatible measurement dynamics. In addition to tracking the extracted MW, analyzing the $I_D$-$V_{GS}$ characteristics throughout cycling is important for reliable FeFET endurance evaluation. These curves provide important information about $V_T$ shifts and SS degradation caused by increased charge trapping.

Overall, this work demonstrates that meaningful FeFET endurance evaluation requires measurement conditions that enable sufficient polarization switching and charge detrapping tailored to the specific device stack. Without rigorous parameter validation, reported endurance metrics risk reflecting measurement artifacts rather than device reliability. Consequently, standardized reporting of pulsing schemes, timing parameters, readout protocols, and transfer curves is essential to enable valid benchmarks across FeFET technologies, material stacks, and interface engineering strategies.

# 4. Methods

## 4.1. Electrical Characterization

The investigated n-type FeFETs were fabricated in GlobalFoundries 28 nm bulk and triple-well technologies with a TiN:Si-doped $HfO_2$:$SiO_2$ gate stack. Each investigated measurement configuration was evaluated on at least three devices to verify reproducibility. All measurements were performed at 300 K. Endurance cycling, readout pulses, and $I_D$-$V_{GS}$ characterization were carried out using a waveform generator fast measurement unit (WGFMU). The pulse parameters are defined as follows: $V_P$ and $V_N$ are the positive and negative pulse amplitudes, respectively, corresponding to program (PRG) and erase (ERS) write pulses that produce the LVT and HVT states. $t_P$ and $t_N$ are the corresponding pulse widths, $t_D$ is the delay between consecutive cycling pulses, $t_{RAW}$ is the read-after-write delay between the last cycling pulse and the subsequent readout, and $t_R$ and $t_F$ are the pulse rise and fall times, respectively.

In the endurance measurements, one cycle is defined according to the applied cycling scheme. For unipolar cycling, one cycle consists of a single positive or negative pulse, whereas for bipolar cycling, one cycle consists of one positive and one negative pulse. The specific pulse polarity and ordering are defined by the corresponding measurement scheme.

The transfer characteristics were measured at $V_D$ = 0.2 V, with $V_G$ swept from -0.5 V to an upper limit of 1.5-2 V depending on the range required for $V_T$ extraction. $V_T$ was extracted at $I_D = 10^{-7}$ A, while the curves were truncated at $I_D = 10^{-6}$ A due to the current-compliance limit. The memory window was defined as MW = HVT - LVT. Endurance was quantitatively defined as the cycle count at which the MW decreased to 50% of its initial value measured at the beginning of cycling. A long read-after-write delay of $t_{RAW} \geq 1$ s was used between the cycling and readout phases to reduce the influence of trapped charge on the extracted $V_T$. The SS was extracted from the transfer characteristics over the $I_D$ range from $10^{-8}$ to $10^{-6}$ A according to SS = $\Delta V_{GS}/\Delta log_{10}\,(I_D)$.

## Supporting Information

Supporting Information is included at the end of this manuscript.

## Acknowledgements

This research was supported by the Israel Science Foundation (ISF Grant No. 3616/24), in part by the Russell Berrie Nanotechnology Institute (RBNI), and by the European Union through NextGenerationEU, the Federal Ministry for Economic Affairs and Climate Action (BMWK), and the State of Saxony through the “EuroFoundry” project within the framework of the “Important Project of Common European Interest – Microelectronics and Communication Technologies.”

During the preparation of this manuscript, the authors used Claude (Anthropic) and ChatGPT (OpenAI) to improve grammar, wording, and readability. All authors reviewed and edited the text and take full responsibility for the content of the publication.

## Conflict of Interest

The authors declare no conflict of interest.

## Data Availability Statement

The data that support the findings of this study are available from the corresponding author upon reasonable request.

# Supporting Information

# Separating Measurement Artifacts from Endurance Degradation in $HfO_x$-Based FeFETs

Gilad Zilberman[1†], Mor-Mordechai Dahan[1†], Yair Keller[1], Halid Mulaosmanovic[2], Stefan Dünkel[2], Johannes Müller[2], Sven Beyer[2], and Eilam Yalon[1*]

*[1]Viterbi Faculty of Electrical and Computer Engineering, Technion–Israel Institute of Technology, Haifa 3200003, Israel*

*[2]GlobalFoundries Fab1 LLC & Co. KG, 01109 Dresden, Germany*

*[†]These authors contributed equally to this work.*

*[*]E-mail: eilamy@technion.ac.il*

## Contents

# Section S1. Band Diagrams of Erased and Programmed FeFET

Band diagrams of the erased and programmed FeFET states were obtained using Sentaurus simulations of the Si:$SiO_2$ IL:$HfO_2$:TiN gate stack. The two states differ not only in the direction of the ferroelectric polarization, which modifies the electrostatic potential and corresponding band bending across the gate stack, but also in the polarity of trapped charge generated during the preceding program or erase operation. Following programming, negative trapped charge associated with electron trapping is present near the $SiO_2$:$HfO_2$ interface, whereas the erased state includes positive trapped charge associated with the negative erase pulse.[1,2]

Although trapping may also occur within the ferroelectric $HfO_2$ layer, only traps at the $SiO_2$:$HfO_2$ interface are included here to illustrate the dominant interfacial trapping contribution considered in the simulation. Negative trapped charge $Q_{ot}<0$ increases the flat-band voltage $V_{FB}$ and shifts $V_T$ toward more positive values, whereas positive trapped charge $Q_{ot}>0$ produces a shift in the opposite direction. The ferroelectric polarization introduces an additional state-dependent electrostatic contribution, resulting in different band bending between the programmed and erased states.

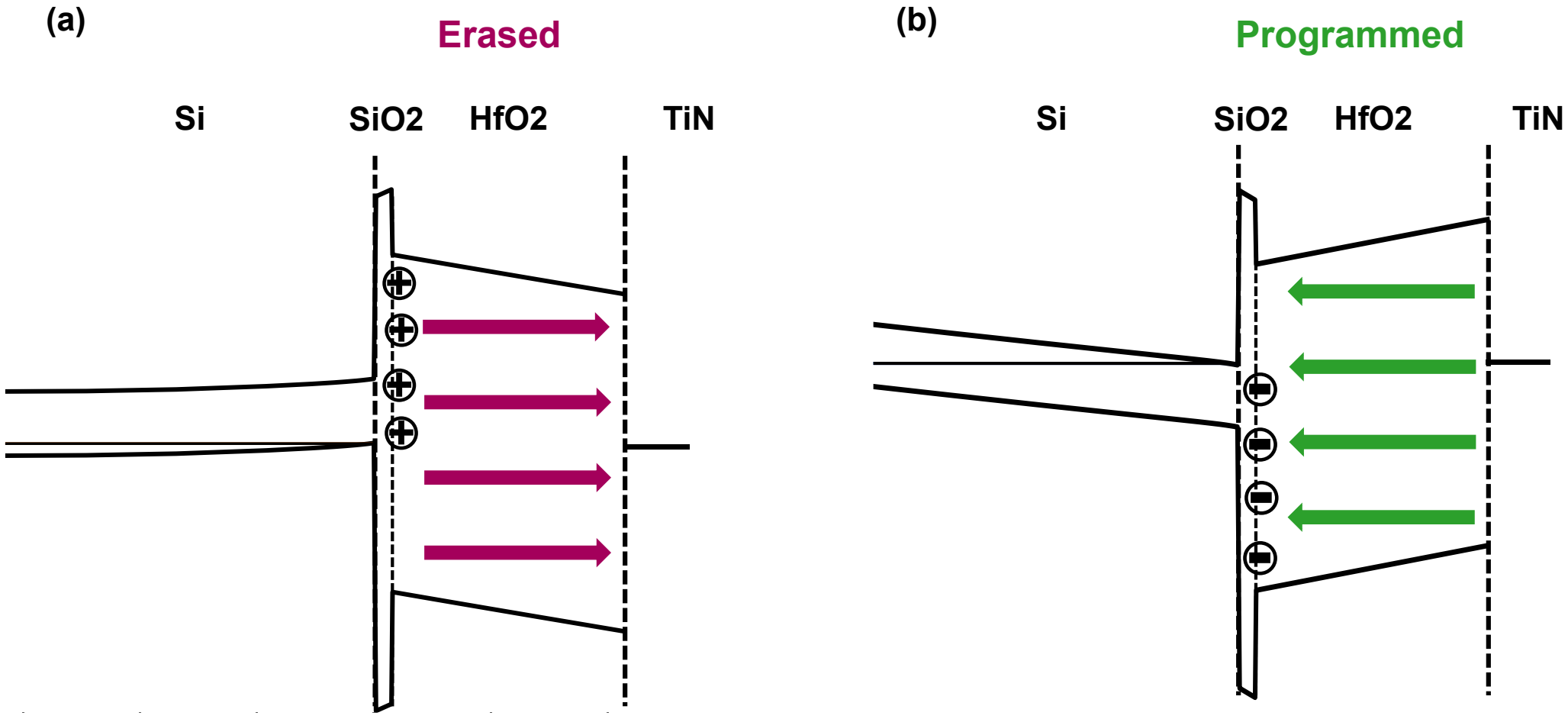

Fig. S1. Simulated FeFET band diagrams illustrating the combined electrostatic effects of ferroelectric polarization and charge trapping. The erased state (HVT) in (a) and the programmed state (LVT) in (b) are shown at $V_{GS}=0$ V following the respective erase and program pulses during trapped-charge relaxation. The arrows indicate the ferroelectric polarization direction, while the circled positive and negative symbols indicate positive and negative trapped charge, respectively, near the $SiO_2$:$HfO_2$ interface. The trapped charges are shown schematically, and the simulated band bending corresponds to one specific case; it varies with the polarization state $P$, the interface and oxide trapped-charge densities $Q_{it}$ and $Q_{ox}$, and the applied bias. Simulation parameters include Ps=2.5 $\mu C/cm^2$, T=300 K, $N_A=10^{16}$ $cm^{-3}$.

# Section S2. Measurement Setup

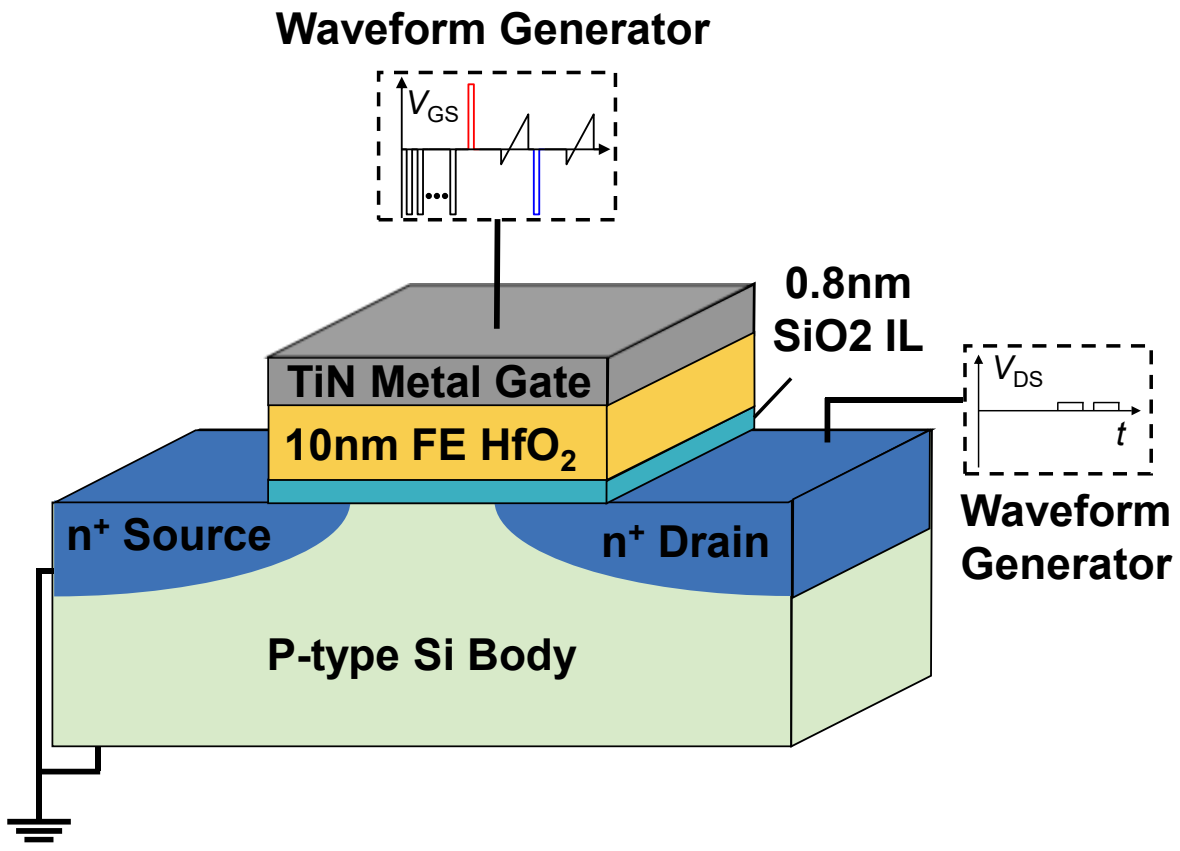

Fig. S2. **Schematic cross-section of the n-type FeFET and measurement setup.** The device consists of a TiN gate electrode, a 10 nm Si-doped $HfO_2$ ferroelectric layer, and an approximately 0.8 nm $SiO_2$ interfacial layer. The gate terminal is used for the applied cycling and readout pulses.[3,4]

# Section S3. Subthreshold Swing Analysis

Subthreshold swing (SS) was extracted from the transfer characteristics acquired during endurance measurements over the drain-current range of $10^{-8}$ to $10^{-6}$ A. In conventional MOS transistors, an increase in SS is commonly associated with an increased density of electrically active traps that degrade gate-to-channel coupling[5]. In FeFETs, however, SS can also be influenced by history-dependent charge trapping and the differential electrostatic response of the ferroelectric gate stack. We therefore use SS only as a qualitative indicator of changes in the device electrostatics and of degradation that affects the channel coupling. No quantitative trap-density extraction is attempted.

In this work, a $V_T$ shift or MW closure accompanied by substantial SS degradation is interpreted as being consistent with more persistent cycling-induced degradation. Conversely, MW closure with little change in SS is consistent with an instability dominated by recoverable charge trapping, incomplete polarization switching, or their combined effects. This comparison is used as supporting evidence and does not uniquely identify the microscopic trap location or degradation mechanism.

# Section S4. Abrupt MW Closure under Unipolar Readout

Fig. S3 provides an additional comparison of BW-UR and BW-BR endurance measurements under unoptimized cycling conditions. Similar to Fig. 5, under BW-UR, the MW closes abruptly at an early stage of cycling, whereas BW-BR exhibits an artificially prolonged apparent endurance. The rapid convergence of LVT and HVT under unipolar readout indicates that the applied cycling conditions are insufficient to maintain complete polarization switching, consistent with incomplete charge relaxation between consecutive cycling pulses. In contrast, the additional opposite-polarity pulse and extended delay introduced by the bipolar readout promote charge detrapping before the transfer characteristics are measured, thereby masking the incomplete switching occurring during cycling. The limited SS degradation observed during the abrupt MW closure further supports that the measured instability is dominated by recoverable charge trapping and incomplete polarization switching rather than irreversible device degradation.

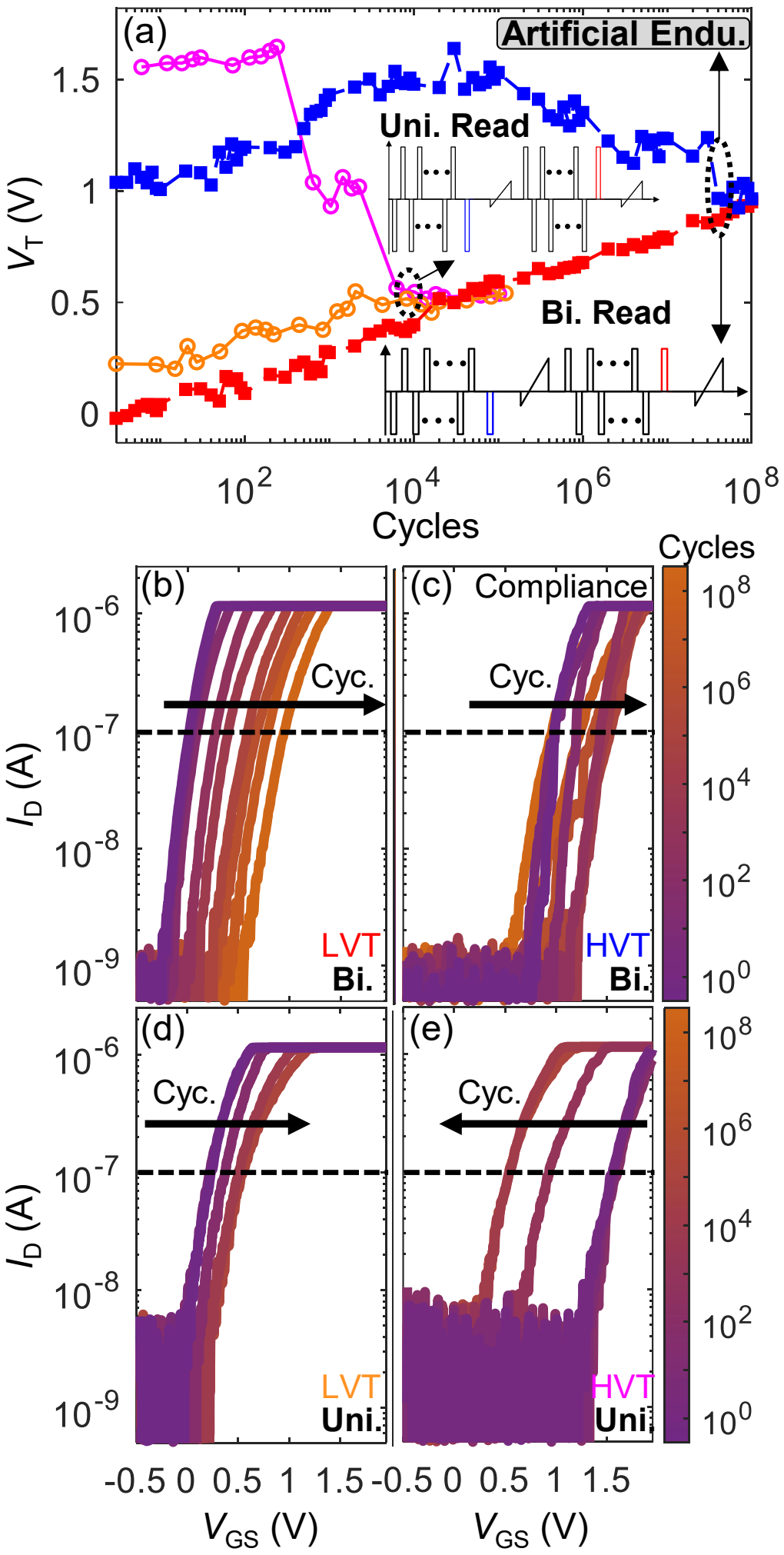

Fig. S3. Abrupt MW closure under unipolar readout reveals incompatible BW cycling conditions that remain masked when bipolar readout is being used. Both measurements were performed on FeFETs with the same device structure and dimensions under identical cycling conditions. (a) MW evolution measured using BW-UR and BW-BR readout schemes. Under BW-UR, LVT and HVT converge abruptly at an early stage of cycling, whereas BW-BR exhibits an artificially prolonged apparent endurance. (b),(c) transfer characteristics measured using bipolar readout while (d),(e) measured using unipolar readout.

# Section S5. Influence of $V_T$ Readout Order in BW-BR Measurements

Fig. S4 compares BW-BR endurance measurements using PN and NP readout sequences, in which LVT and HVT are measured first, respectively. The readout order has only a minor influence under these conditions, indicating that the bipolar readout enables sufficient polarization switching such that the state measured first does not substantially affect the extracted endurance. Measurements performed under nonoptimized conditions similarly show prolonged apparent endurance for both PN and NP readout. This artificially prolonged endurance arises because each bipolar readout sequence restores the device to a fully switched polarization state, whereas the effectiveness of polarization switching during the subsequent cycling pulses progressively decreases as cycling proceeds. Because both PN and NP readout sequences provide this periodic restoration of the MW, they yield similar apparent endurance under nonoptimized conditions.

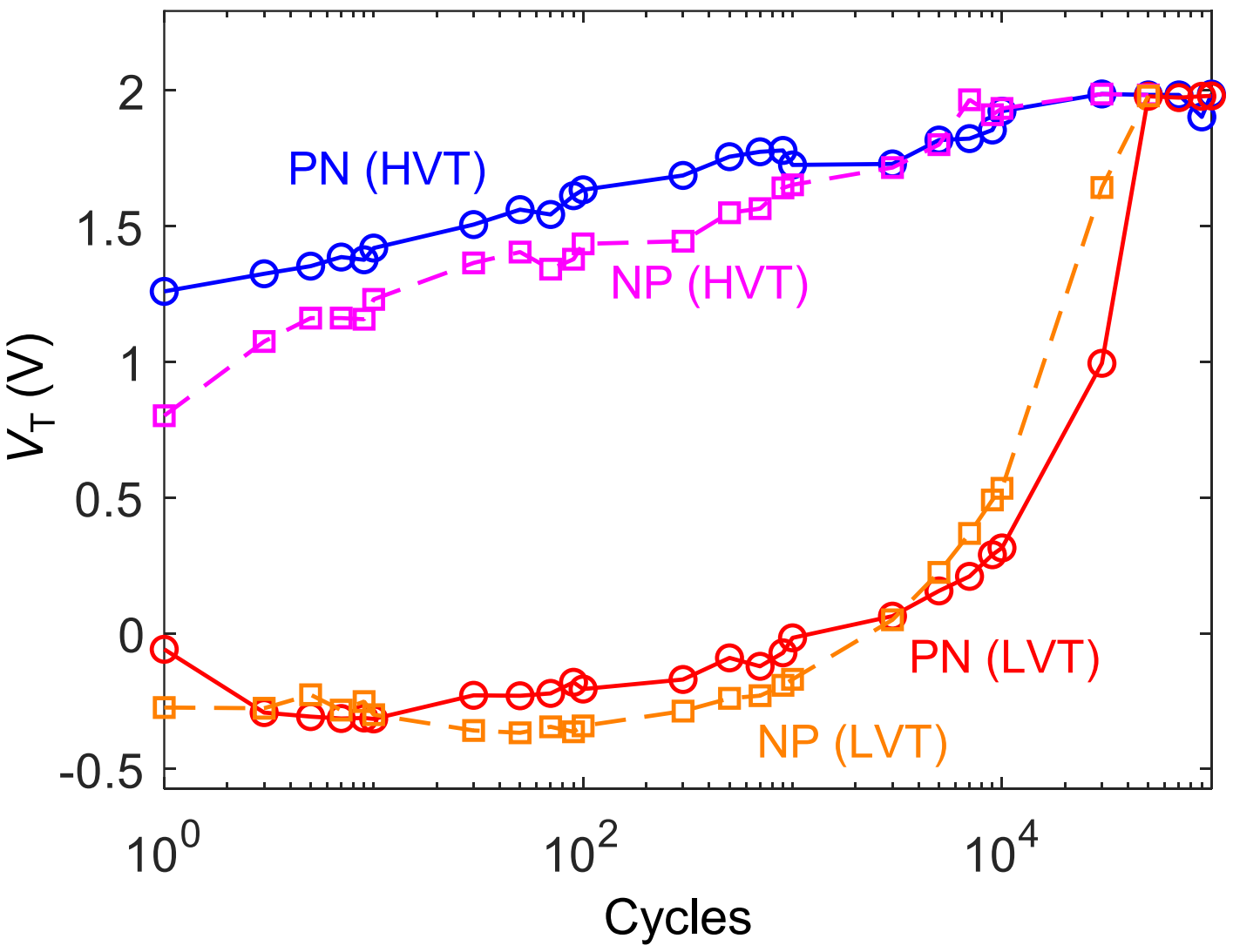

Fig. S4. Comparison of bipolar write bipolar read FeFET endurance measurements using PN and NP readout orders, where LVT and HVT are measured first, respectively. Both measurements were performed on the same triple-well (TW) FeFET with W=L=0.5 μm under identical conditions of $V_P$=5 V, $V_N$=-5 V, $t_P$=$t_N$=100 μs, $t_D$=1 s, and $t_{RAW}$=3 s. The PN results (blue and red) show no substantial difference from the corresponding NP results (magenta and orange), indicating only a minor influence of the readout order on the extracted endurance.

# Section S6. Influence of Cycling Pulse Rise and Fall Time on Endurance

Fig. S5 compares endurance measurements using triangular cycling pulses with $t_R$=$t_F$=50 ns and $t_R$=$t_F$=500 ns. As shown in Fig. S5(a), the 50 ns condition exhibits a substantially longer apparent endurance than the 500 ns condition. During repeated cycling, the short inter-pulse delays limit charge relaxation between pulses, while the short 50 ns rise and fall times limit field-assisted detrapping during the opposite-polarity pulses. As a result, trapped charge progressively accumulates and increasingly screens the applied field.[6] Although the pulses initially induce polarization reversal, their ability to maintain complete switching progressively decreases with cycling. Consequently, a larger fraction of the cycling pulses produces only partial polarization reversal. This reduces the number of effective switching events relative to the nominal cycle count, thereby extending the apparent endurance. The periodic bipolar readout provides additional detrapping and polarization reversal, partially restoring switching before the subsequent cycling block. As a result, the first cycling pulses following each readout can again contribute to the MW evolution, whereas their effectiveness progressively decreases as trapped charge reaccumulates during the cycling block. In contrast, the longer 500 ns pulses provide a longer high-field interval, allowing more effective charge detrapping and polarization reversal during cycling, such that a larger fraction of the cycling pulses remains effective.

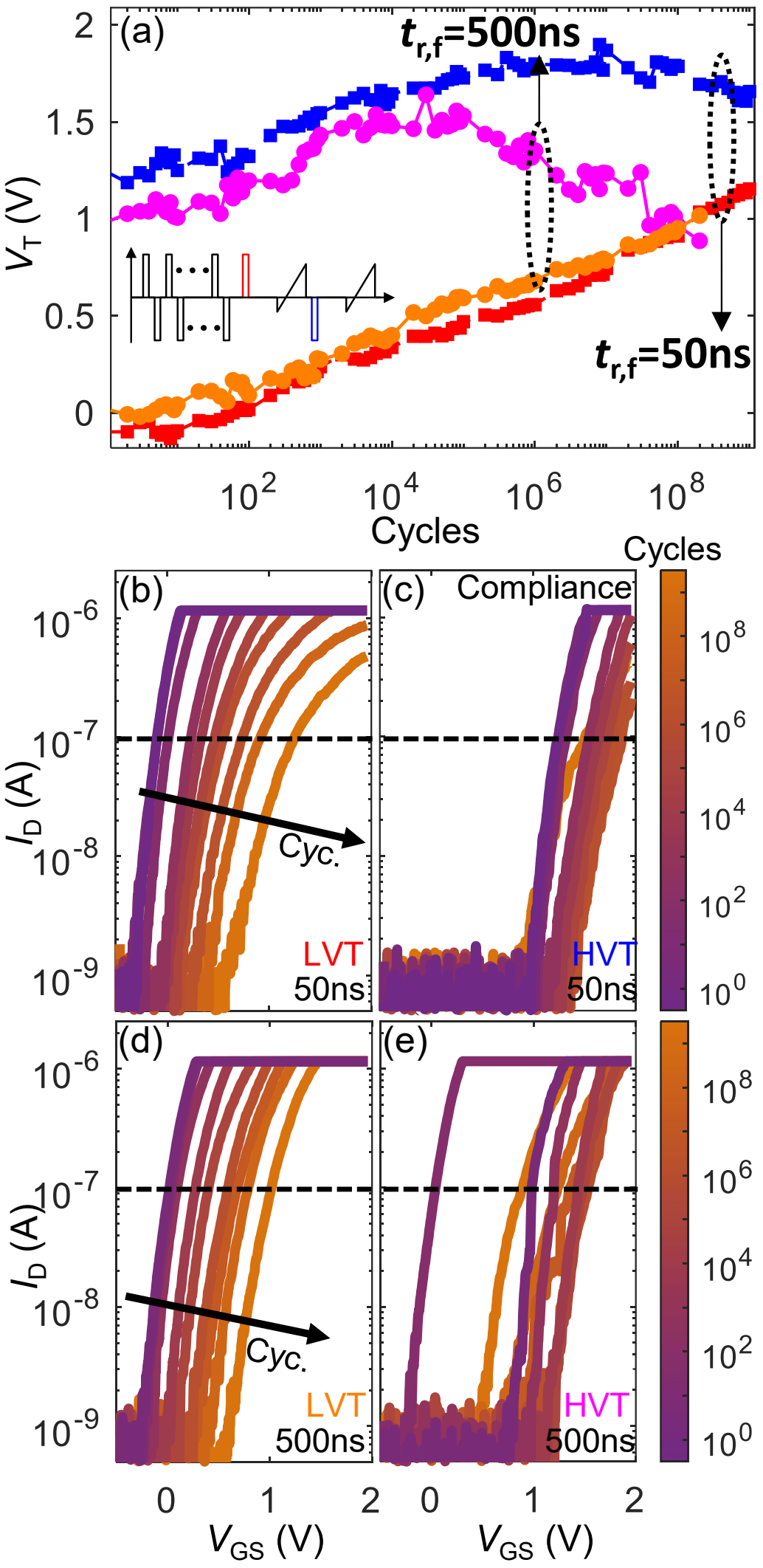

Fig. S5. Comparison of FeFET endurance measured using triangular cycling pulses with rise and fall times of $t_R$=$t_F$=50 ns and $t_R$=$t_F$=500 ns**.** Both measurements were performed on the same triple-well (TW) FeFET with W=L=0.5 μm under identical measurement conditions of $V_P$=4.5 V, $V_N$=-4.8 V, $t_D$=1 μs, and $t_{RAW}$=3 s. (a) Extracted LVT and HVT as a function of cycle count for the two pulse slopes. The shorter rise and fall times result in a substantially longer apparent endurance. (b,c) Corresponding $I_D$-$V_{GS}$ characteristics for $t_{R,F}$=50 ns and (d,e) for $t_{R,F}$=500 ns. In each row, the left and right panels show the transfer characteristics used to extract LVT and HVT, respectively, while the color scale indicates the cycle count.